\documentclass[pdflatex,sn-mathphys-num]{sn-jnl}

\usepackage{gensymb}
\usepackage{graphicx}%
\usepackage{multirow}%
\usepackage{amsmath,amssymb,amsfonts}%
\usepackage{amsthm}%
\usepackage{mathrsfs}%
\usepackage[title]{appendix}%
\usepackage{xcolor}%
\usepackage{textcomp}%
\usepackage{manyfoot}%
\usepackage{booktabs}%
\usepackage{algorithm}%
\usepackage{algorithmicx}%
\usepackage{algpseudocode}%
\usepackage{listings}%
\usepackage{dsfont}
\usepackage{subcaption}
\usepackage{enumitem}

\begin{document}

\title[Radiative corrections favor light neutrino masses]{Radiative corrections favor light neutrino masses}

\author[1]{\fnm{Diego} \sur{Buccio}}

\author[1]{\fnm{Astrid} \sur{Eichhorn}}

\author[1]{\fnm{Zois} \sur{Gyftopoulos}}

\author[2]{\fnm{Aaron} \sur{Held}}

\affil[1]{\orgdiv{Institut f\"ur Theoretische Physik}, \orgname{Universit\"at Heidelberg}, \orgaddress{\street{Philosophenweg 12 \& 16}, \postcode{69120} \city{Heidelberg}, \country{Germany}}}

\affil[2]{\orgdiv{Laboratoire d’\'etude de l’Univers et des ph\'enom\`enes eXtr\^emes (LUX)}, \orgname{Observatoire de Paris, Universit\'e PSL, Sorbonne Université, CNRS}, \orgaddress{92190 \city{Meudon}, \country{France}}}

\abstract{In a setting in which neutrinos are purely Dirac and the mass differences between them are fixed to the observed values, we find that the absolute neutrino mass scale is bounded from above. Radiative corrections drive the electron neutrino mass towards an attractor from above. At the resulting upper bound, the observed configuration of neutrino mixing angles does not constitute an attractor. To suppress radiative corrections that would drive the neutrino mixing angles towards zero and outside of the 95\% confidence interval of experimental values, it has to hold that $m_{\nu_e}< 0.55\, \rm eV$ under the assumption of no new physics below the Planck scale.
This bound becomes significantly sharper in the asymptotically safe Standard Model, which unifies the Standard Model with quantum gravity. In this setting, which also prohibits neutrinoless double beta decay, we obtain the testable prediction that $m_{\nu_e} < 0.25 \, \rm eV$.}


\maketitle

\newpage

\section{Introduction}

The smallness of neutrino masses is 
one of the central puzzles in particle physics. In comparison to the masses of charged Standard Model (SM) fermions, neutrinos are extraordinarily light. This gap in the fermion masses is often interpreted as evidence that neutrino masses require an explanation beyond the Standard Model (SM), see, e.g.,~\cite{Minkowski:1977sc,Yanagida:1980xy,Gell-Mann:1979vob, Mohapatra:1979ia} and the reviews~\cite{King:2003jb,Mohapatra:2005wg,Mohapatra:2006gs,Langacker:2011bi,deGouvea:2016qpx,Cai:2017jrq,SajjadAthar:2021prg,Granelli:2024nmo}.
Here, we explore a different resolution based on the effects of radiative corrections. %

Radiative corrections change the values of couplings in the SM, including Yukawa couplings and mixing parameters. Therefore, radiative corrections can drive SM parameters towards attractors. 
Values of couplings close to such attractors are theoretically preferred.
Thus, it is critical to account for radiative corrections, if one seeks to explain which values of masses and mixing angles for neutrinos are theoretically preferred.

A first hint that such a perspective is indeed illuminating was already found in~\cite{Babu:1993qv,Chankowski:1993tx,Chankowski:1999xc,Casas:1999tg,Antusch:2001ck,Tanimoto:1995bf,Chankowski:2000fp,Haba:2000tx,Chen:2001gk,Ellis:1999my,Chankowski:2001mx,Balaji:2000au,Antusch:2001vn,Miura:2002nz,Antusch:2002rr,Antusch:2003kp,Antusch:2005gp,Casas:2003kh,Parida:2002gz,Ohlsson:2013xva,Xing:2020ijf,Lindner:2005as,Eichhorn:2025sux}, where it was discovered that for a quasi-degenerate neutrino mass spectrum -- i.e., for small neutrino mass splittings, compared to the absolute neutrino mass scale  -- radiative corrections drive the mixing angles towards an attractor at vanishing values that are incompatible with experiment. We take this hint as a motivation for a fully-fledged, comprehensive analysis of radiative corrections in the neutrino sector, including for realistic values of mass splittings. In particular, we discover a new attractor in the neutrino sector and derive a quantitative upper bound on the effective electron neutrino mass. This bound explains, why experiments have not measured an electron neutrino mass above $m_{\nu_e}=0.55\, \rm eV$.

The above bound becomes even more stringent, when we account for radiative corrections from gravity. The gravitational interaction must necessarily be included, because the SM is not a complete description of all interactions in Nature.
Asymptotically safe quantum gravity provides a quantum-field theoretic framework, where radiative corrections of gravity can be accounted for in a controlled manner. We are therefore able to include radiative corrections of all known particles and interactions. Within this setting, under technical assumptions quantifying the avoidance of fine-tuning, we make a testable prediction for the electron neutrino-mass, $m_{\nu_e}<0.25\, \rm eV$. This prediction connects quantum properties of gravity to current neutrino experiments such as 
KATRIN~\cite{KATRIN:2019yun,KATRIN:2021uub,KATRIN:2024cdt}, HOLMES \cite{Alpert:2025tqq}, and ECHo \cite{ECHo:2025ook}
as well as next-generation proposals including Project-8~\cite{Project8:2017nal,Stachurska:2023ufl}, QTNM~\cite{Amad:2024jod}, PTOLEMY~\cite{PTOLEMY:2019hkd}, and the proposed KATRIN++ programme~\cite{Schlosser:2025vla}.

\section{Established properties of neutrinos
}

Neutrino oscillation experiments establish that neutrinos are massive and that their mass eigenstates are nontrivial mixtures of the flavor eigenstates~\cite{Pontecorvo:1957cp,Maki:1962mu}. This mixing is encoded in the Pontecorvo–Maki–Nakagawa–Sakata (PMNS) mixing matrix~\cite[Ch.~14]{ParticleDataGroup:2026mpi}. 
Accommodating masses and mixing requires an extension of the SM. The minimal extension consists in adding three right-handed neutrinos and assuming that neutrino masses arise exclusively from Yukawa couplings to the Higgs field of the SM. An additional Majorana mass term violates lepton-number-conservation in the neutrino sector and we set it to zero here.
We work in this minimal extension and therefore assume that neutrinos are Dirac fermions, which results in a conserved lepton number.
A discovery of neutrinoless double beta decay~\cite{Bilenky:1987ty,Avignone:2007fu,Vergados:2012xy,Gomez-Cadenas:2023vca,Dolinski:2019nrj}, as searched for by current experiments such as KamLAND-Zen~\cite{KamLAND-Zen:2024eml}, LEGEND~\cite{LEGEND:2025jwu}, and CUORE~\cite{CUORE:2021mvw} would therefore immediately rule out the minimal extension of the SM we consider.
\\

The mixing parameters as well as the two independent differences of squared masses are by now well constrained, see \cite{Esteban:2024eli,ParticleDataGroup:2026mpi,Capozzi:2025wyn,Super-Kamiokande:1998kpq,Super-Kamiokande:2023ahc,T2K:2023smv,T2K:2024wfn,T2K:2025wet,ANTARES:2012tem,IceCubeCollaboration:2024ssx,NOvA:2025tmb,MINOS:2020llm,KamLAND:2013rgu,DoublECHooz:2019qbj,DayaBay:2022orm,RENO:2018dro,Borexino:2013zhu,SNO:2011hxd,SNO:2025koj} and~\cite{Esteban:2024eli,ParticleDataGroup:2026mpi,Capozzi:2025wyn,Super-Kamiokande:1998kpq,Super-Kamiokande:2023ahc,T2K:2023smv,T2K:2024wfn,T2K:2025wet,ANTARES:2012tem,IceCubeCollaboration:2024ssx,NOvA:2025tmb,MINOS:2020llm,KamLAND:2013rgu,OPERA:2018nar,DayaBay:2022orm,RENO:2018dro,Borexino:2013zhu,SNO:2011hxd,SNO:2025koj}, respectively.
The absolute neutrino mass scale, equivalently parametrized by the lightest neutrino mass, therefore remains as a key free parameter of the neutrino spectrum in this minimal extension of the Standard Model.

The three neutrino mass eigenstates are $m_1, m_2$ and $m_3$ and their squared differences, which we refer to as mass splittings for the remainder of the paper, are determined by solar and atmospheric neutrino oscillations ~\cite{Esteban:2024eli,ParticleDataGroup:2026mpi,Capozzi:2025wyn,Super-Kamiokande:1998kpq,Super-Kamiokande:2023ahc,T2K:2023smv,T2K:2024wfn,T2K:2025wet,ANTARES:2012tem,IceCubeCollaboration:2024ssx,NOvA:2025tmb,MINOS:2020llm,KamLAND:2013rgu,OPERA:2018nar,DayaBay:2022orm,RENO:2018dro,Borexino:2013zhu,SNO:2011hxd,SNO:2025koj}
\begin{align}
    \Delta m_{\rm sol}^2 \equiv\Delta m_{21}^2 = m_2^2-m_1^2
    \simeq 7.6 \times10^{-5}\mathrm{eV}^2 
\end{align}
and
\begin{align}
    \Delta m_{\rm atm}^2\equiv
    \begin{cases}
        m_3^2-m_2^2 \simeq 2.445\times10^{-3}\mathrm{eV}^2, & \text{normal ordering},\\
        m_2^2-m_3^2 \simeq 2.52\times10^{-3}\mathrm{eV}^2, & \text{inverted ordering}.
    \end{cases}
\end{align}
For normal ordering, $m_1$ is the lightest eigenstate, whereas for inverted ordering, $m_3$ is the lightest eigenstate.

Neutrino flavor and mass eigenstates are significantly mixed. Oscillation experiments firmly establish that the mixing matrix is not close to diagonal~\cite{Esteban:2024eli,ParticleDataGroup:2026mpi,Capozzi:2025wyn,Super-Kamiokande:1998kpq,Super-Kamiokande:2023ahc,T2K:2023smv,T2K:2024wfn,T2K:2025wet,ANTARES:2012tem,IceCubeCollaboration:2024ssx,NOvA:2025tmb,MINOS:2020llm,KamLAND:2013rgu,DoublECHooz:2019qbj,DayaBay:2022orm,RENO:2018dro,Borexino:2013zhu,SNO:2011hxd,SNO:2025koj}, with current PDG reference values of~\cite{ParticleDataGroup:2026mpi} $\sin^2\theta_{12}\simeq 0.30$, $\sin^2\theta_{13}\simeq 0.021$, and $\sin^2\theta_{23}\simeq 0.53$ for normal ordering or $\sin^2\theta_{23}\simeq 0.52$ for inverted ordering, while the CP-violating phase $\delta_\text{CP}$ is compatible with $\pi$ in normal ordering and with $\frac32 \pi$ in inverted ordering, see~\cite{Esteban:2024eli,Capozzi:2025wyn} for complementary fits.

To measure the absolute neutrino mass scale in the laboratory, one can determine the effective electron neutrino mass $m_{\nu_e}$, because the eigenstates are significantly mixed,
\begin{equation}
m_{\nu_e}^2\equiv \cos(\theta_{12})^2 \cos(\theta_{13})^2 m_1^2 + \sin (\theta_{12})^2 \cos(\theta_{13})^2 m_2^2 + \sin({\theta_{13}})^2m_3^2.
\end{equation}
This mass is targeted by the KATRIN experiment\footnote{The KATRIN experiment reports bounds for electron anti-neutrinos. Throughout this work, we assume that neutrinos and anti-neutrinos have identical masses.}, which has obtained the upper bound $m_{\nu_e} < 0.45\,\mathrm{eV}$ at 90\% confidence~\cite{KATRIN:2019yun,KATRIN:2021uub,KATRIN:2024cdt}.
A number of next-generation proposals aim to extend direct sensitivity further into the sub-eV regime, including Project~8~\cite{Project8:2017nal,Stachurska:2023ufl}, QTNM~\cite{Amad:2024jod}, PTOLEMY~\cite{PTOLEMY:2019hkd}, the proposed KATRIN++ programme~\cite{Schlosser:2025vla}, and possible future development of experiments measuring the electron neutrino mass directly, such as  HOLMES~\cite{Alpert:2025tqq} and ECHo~\cite{ECHo:2025ook}.

Cosmological observations also provide constraints~\cite{WMAP:2008lyn,Planck:2013pxb,Palanque-Delabrouille:2019iyz,eBOSS:2020yzd,DiValentino:2021hoh,Brieden:2022lsd,ACT:2023kun,DESI:2024mwx, DESI:2025zgx,DES:2021wwk}.
Within the standard cosmological $\Lambda$CDM model, they constrain the total neutrino mass $m_\text{tot}\!=\!\sum_i m_i$ from above, yielding $m_\text{tot}<0.06\,\text{eV}$.

Against this experimental background, we ask two questions: 
\begin{itemize}
\item Why is the absolute neutrino mass scale $m_{\nu_e}$ not significantly higher?
\item Is the absolute neutrino mass scale $m_{\nu_e}$ sensitive to gravitational corrections, even though it is widely separated from the scale of quantum gravity? 
\end{itemize}
As we will see below, radiative corrections provide answers to both these questions.

\section{Radiative corrections in the Standard Model favor light neutrinos}
\label{sec:upperboundsec}
In this section, we explain why the absolute neutrino mass scale is not significantly higher in the SM. We do so in two steps: first, we discover a new attractor for the neutrino mass that bounds
the order of magnitude for the electron neutrino mass and provides an a-posteriori explanation why experiments have so far only achieved an upper bound. Second, we refine 
this theoretical explanation by leveraging a previously known attractor for the mixing angles: 
to avoid the experimentally excluded configurations favored by this attractor, we must bound the electron neutrino mass from above.

\subsection{Radiative corrections in the Standard Model}
In the SM, all fermion masses are generated by Yukawa couplings to the Higgs vacuum expectation value. To leading order, we can thus treat the observed masses and their differences as directly proportional to the respective Yukawa coupling. In our setting for the neutrino sector, this is also true for neutrino masses, which are set by three distinct Yukawa couplings. Majorana mass terms vanish in this setting. 
Radiative corrections modify these coupling parameters, as has been studied for the neutrino sector in \cite{Babu:1993qv,Chankowski:1993tx,Chankowski:1999xc,Casas:1999tg,Antusch:2001ck,Tanimoto:1995bf,Chankowski:2000fp,Haba:2000tx,Chen:2001gk,Ellis:1999my,Chankowski:2001mx,Balaji:2000au,Antusch:2001vn,Miura:2002nz,Antusch:2002rr,Antusch:2003kp,Antusch:2005gp,Casas:2003kh,Parida:2002gz,Ohlsson:2013xva,Xing:2020ijf,Lindner:2005as,Eichhorn:2025sux}.

Radiative corrections accumulate across energy scales, such that they set values of SM parameters in motion. 
Under such motion in the SM parameter space -- known as the Renormalization Group (RG) flow, see App.~\ref{app:flowequations} for technical details -- couplings 
are driven towards attractors in the parameter space. Such attractors correspond to theoretically preferred parameter values. 
Thus, an experimental value corresponding to such an attractor does not require a special explanation. 
In contrast, if an experimental measurement yields a parameter value away from such an attractor, a high burden of explanation is placed on the UV theory. The UV theory must provide the special initial condition that enables the coupling to avoid the attractor. 
The main principle that we use in this paper is therefore that parts of the neutrino parameter space in which such attractors have sufficient strength to determine parameter values, should be avoided.
\\

The simplest examples for such attractors are fixed points. These are values of parameters which do not change at all under radiative corrections. Such fixed points are typically relatively easy to identify. 
The observed parameters in the lepton sector of the SM do not lie close to any of these fixed points.
Accordingly, attention has shifted away from attempting to explain the low absolute neutrino mass scale in such terms and instead, other explanations, such as the Seesaw mechanism \cite{Minkowski:1977sc, Gell-Mann:1979vob, Yanagida:1979as, Glashow:1979nm, Mohapatra:1979ia, Schechter:1981cv, King:2003jb} as well as discrete symmetries~\cite{Altarelli:2010gt,Feruglio:2017spp,Granelli:2025lds} 
are often invoked.
 
However, more complex attractors can exist, which do not correspond to fixed points, but nevertheless generate robust correlations between different SM coupling parameters. In particular, such attractors may themselves depend on additional parameters, such as the cutoff scale $\Lambda_{\textrm{UV}}$ of the SM. 
The presence of such an attractor is easy to miss with analytic studies. 
Finding it may rely on numerical studies of large sample sets of SM parameters, supplemented by asymptotic analysis in certain limits in the space of couplings. This is the strategy that we follow here.

\subsection{A new attractor for the neutrino mass scale
}\label{sec:minimal-fractional-mass-splitting}

Radiative corrections affect all three neutrino masses. The mass splittings between them have already been measured. Nevertheless, it is instructive to consider radiative corrections in a larger parameter space, in which not just the absolute neutrino mass scale, but also the small mass splitting $\Delta m_{21}^2$ is a free parameter. The larger mass splitting $\Delta m_{32}^2$ is fixed to its observed central value; our results do not depend on this choice, as long as $\Delta m_{32}^2 \gg \Delta m_{21}^2$.
We discover that this parameter space contains an attractor. This attractor correlates the mass difference $\Delta m_{21}^2$ with the effective electron neutrino mass $m_{\nu_e}^2$. The attractor is not symmetric: it is strongly attractive from larger electron neutrino mass, but exerts little influence for smaller electron neutrino masses. This is because, lower electron neutrino masses suppress the overall strength of radiative corrections. Therefore, parameter values converge onto the attractor from above. Thus, the attractor results in an inequality, rather than an equality, namely
\begin{eqnarray}\label{eq:electronnumassbound}
   m_{\nu_e}^2 \approx m_{\nu_1}^2 \lesssim \frac{16 \pi^2 \Delta m_{21}^2}{3 y_{\tau}^2 (2 - c_0) \ln \left(\frac{\Lambda_{\rm UV}}{171 \, {\rm GeV}} \right) }\;.
\end{eqnarray}
We analytically derive this inequality in App.~\ref{app:attractorsGen}.
Given this inequality, we can use the experimental value for $\Delta m_{21}^2$ as an input to bound the electron neutrino mass from above. 

The value of this upper bound depends on the Yukawa couplings of the charged leptons. Because the tau-lepton is significantly heavier than the muon and the electron, we can effectively neglect all but $y_{\tau}$. In addition, the upper bound depends 
on the UV cutoff scale of the SM, $\Lambda_{\rm UV}$. The higher the cutoff scale, the lower the electron neutrino mass -- reminiscent of the Seesaw mechanism, but without Majorana masses. Finally, the upper bound depends on the mixing angles, and more specifically their values at the UV cutoff scale. This is encoded in 
\begin{equation}
c_0= |U_{e1}|^2 + |U_{e2}|^2 + |U_{\mu 1}|^2 + |U_{\mu2}|^2\bigg|_{\Lambda_{\textrm{UV}}} = 1 + \cos^2\theta_{23} \cos^2\theta_{13}\bigg|_{\Lambda_{\textrm{UV}}}\;.
\end{equation}
To provide a quantitative estimate of the upper bound, we thus require information on $c_0$. To obtain this, we turn our attention to radiative corrections for the mixing angles next.

\subsection{Avoiding unphysical attractors for the mixing angles}
\label{sec:tension-with-strong-mixing}

We are now interested in the effect of radiative corrections on the mixing angles. There are attractors for the mixing angles, which are fixed points. These fixed points are important, because for a significantly fast or long flow, they predict the values of the mixing angles. 
In particular, a non-mixing configuration is a fixed point, see App.~\ref{sec:FixedPointAttractor} for a detailed review. For normal ordering this fixed point lies at
\begin{equation}
\theta_{12}=0,\, \theta_{13}=0,\, \theta_{23}=0.\label{eq:non-mixing-configuration}
\end{equation}
For this configuration of angles, the CP phase becomes unphysical.\footnote{The case of inverted ordering amounts to a relabelling. The fully radiatively stable configuration remains non-mixing, but corresponds to a permutation of the neutrino mass eigenstates rather than to $U_\text{PMNS}\rightarrow \mathds{1}$ in the conventional labelling. Nevertheless, the radiative preference for non-mixing applies to both mass orderings and does not itself favor normal over inverted ordering.}

This fixed point has been discussed previously, both, for the quark mixing (CKM) matrix~\cite{Ma:1979cw,Pendleton:1980as,Hill:1980sq,Babu:1987im,Alkofer:2020vtb,Dolan:2026gvw,Dolan:2026vio}, and also for the lepton mixing (PMNS) matrix~\cite{Babu:1993qv,Chankowski:1993tx,Chankowski:1999xc,Casas:1999tg,Antusch:2001ck,Tanimoto:1995bf,Chankowski:2000fp,Haba:2000tx,Chen:2001gk,Ellis:1999my,Chankowski:2001mx,Balaji:2000au,Antusch:2001vn,Miura:2002nz,Antusch:2002rr,Antusch:2003kp,Antusch:2005gp,Casas:2003kh,Parida:2002gz,Ohlsson:2013xva,Xing:2020ijf,Lindner:2005as}. 
These studies find that for a high absolute neutrino mass scale, i.e., a quasi-degenerate neutrino mass spectrum, the mixing angles approach zero relatively quickly. As the absolute mass scale is lowered, the strength of this attractor decreases, but is never completely turned off.

Experimental measurements that differ from this attractor can only occur, if one of the following three alternatives is realized:
\begin{itemize}
\item
\textbf{a) Low cutoff:} 
The flow is not long enough, i.e., the cutoff scale, beyond which radiative corrections from new degrees of freedom destroy the attractor, is low. This requires new degrees of freedom at low scales.
\item
\textbf{b) Small radiative corrections:}
The flow is very slow, i.e., the strength of the attractor is low. This requires the effects of radiative corrections from distinct degrees of freedom to either cancel or to be sufficiently suppressed. This only happens in parts of the SM parameter space and thus results in constraints on the SM parameters.
\item 
\textbf{c) Fine-tuning:}
If there are very significant amounts of fine-tuning, attractors can be avoided. This requires that the parameter values at the UV cutoff are fine- tuned to special values. 
\end{itemize}
We consider alternative a) disfavored, given that the Higgs mass measurement~\cite{ATLAS:2012yve,CMS:2012qbp} at the LHC shows that the SM can consistently be extended all the way to the Planck scale~\cite{Lindner:1985uk,Hambye:1996wb,Bezrukov:2012sa,Shaposhnikov:2026fdj}\footnote{This is compatible with an explanation for dark matter and matter-antimatter asymmetry, if the corresponding new physics do not result in large radiative corrections for the SM.}.
Our aim is to avoid alternative c), because we are looking for a self-consistent explanation of the SM parameters within the SM, without calling upon special properties of an unknown UV theory. This leaves us with alternative b). Thus, we investigate the strength of attraction of the fixed point throughout the neutrino parameter space. 
Close to the non-mixing configuration (see Eq.~\eqref{eq:non-mixing-configuration}), this strength can be quantified analytically.
We do so in Sec.~\ref{sec:FixedPointAttractor}. Here, it suffices to note that the strength increases with the absolute neutrino mass scale, if all other parameters are held fixed. 

We aim to quantify the avoidance of alternative c) (fine-tuning). To that end, we rely on experimental data: we allow the mixing angles to move within the confidence intervals of the experimental measurements.
Specifically, we require that the mixing angles do not move out of the $n$-sigma confidence interval of the experimental measurements of mixing angles, see App.~\ref{sec:PMNS-mechanism-details} for a detailed exposition. This fixes the values of the mixing angles in the UV and thus $c_0$ in Eq.~\eqref{eq:electronnumassbound}. 

\subsection{Quantitative values of the bounds}
\begin{figure}[!t]
\begin{center}
\includegraphics[trim={1.5cm 3cm 2cm 2.5cm},clip,width=\linewidth]{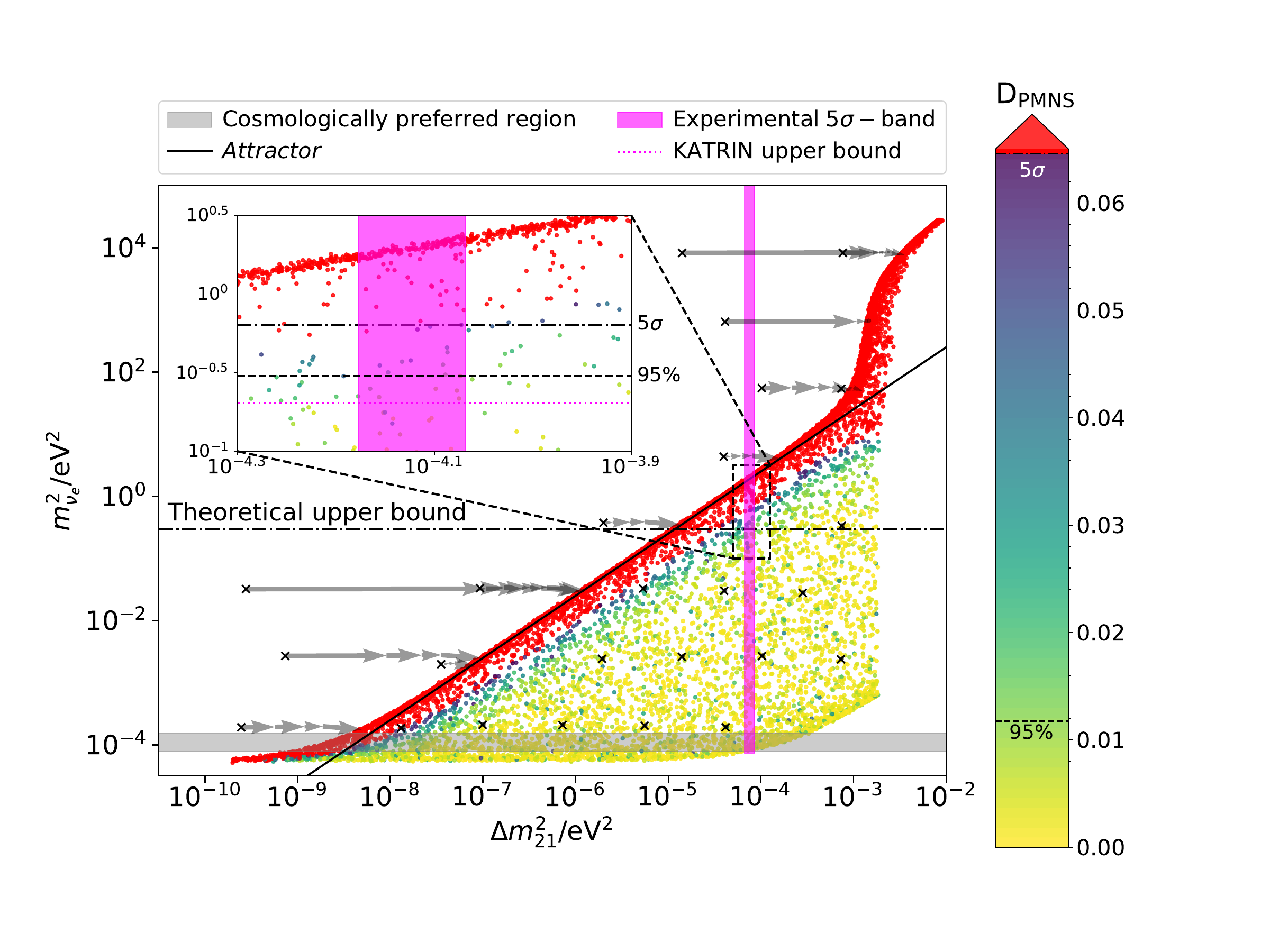}
\end{center}
\caption{\label{fig:SM} 
We show the endpoints in the SM parameter space to which radiative corrections drive the parameter values. Their color shows the distance $D_{\rm PMNS}$ of the PMNS matrix, encoding the mixing angles, from its experimental configuration \cite{ParticleDataGroup:2024cfk}. This quantifies to which extent fine-tuning can be avoided for these points. The corresponding 95 \% confidence interval realizes alternative b) (small radiative corrections) and thus avoids c) (fine-tuning) to a satisfactory degree. The black crossed points are a representative sample of UV initial conditions and the arrows indicate how radiative corrections drive them towards the attractor.
 }
\end{figure}

We are now in a position to derive a quantitative upper bound for the electron neutrino mass. For the observed mixing angles and using the prescription in App.~\ref{sec:PMNS-mechanism-details}, we have that, $c_0=1.4566$. We obtain $m_{\nu_e}<1.38 \, \rm eV$, which corresponds to the black line in Fig.~\ref{fig:SM}, resulting from
\begin{equation}\label{eq:numericalSM}
m_{\nu_e}^2 = 10^{4.4}\Delta m_{12}^2.
\end{equation}
At this value of the electron neutrino mass, alternative c) (fine-tuning) cannot be completely avoided for the mixing angles, indicated by the quantitative measure $D_{\rm PMNS}$ in Fig.~\ref{fig:SM}. 
To fully avoid fine-tuning and keep the mixing angles within a 95 \% confidence interval around the measured values, we must restrict to the numerically determined upper bound
\begin{equation}
m_{\nu_e}<m_{\nu_e,\, \rm SM}^{(95\%)}=0.55\, \rm eV.
\end{equation}
This is indicated by the color-coding in Fig.~\ref{fig:SM}: the red points are outside this interval and even outside the 5 $\sigma$ interval; instead, we must limit ourselves to electron neutrino masses corresponding to yellow points to remain within the $95\%$ confidence interval.
 
Our strict upper bound, $m_{\nu_e}<1.38\, \rm eV$, is of a different character than the $95\%$ threshold of $m_{\nu_e}<0.55\, \rm eV$: the strict upper bound is a universal consequence of an attractor for the neutrino mass. In contrast, the $95\%$ threshold arises because we must \emph{avoid} an attractor for the mixing angles.

\section{Radiative corrections from quantum gravity favor light neutrinos}
\label{sec:sensitivity-to-uv-completion}
When new physics is added to the SM, it may impact the bounds we have derived in the previous sections. The only new physics we know with certainty is missing in the SM is the gravitational interaction. Because our bounds arise in a setting in which the cutoff scale for the SM is the Planck scale, it is natural to add gravity in a next step.
We expect this to sharpen the bounds, based on the following reasoning: Our bounds arise from radiative effects, which accumulate, the larger the range of scales, over which they are active.

\begin{figure}
\begin{center}
\includegraphics[trim={1.5cm 3cm 2cm 2.5cm},clip,width=\linewidth]{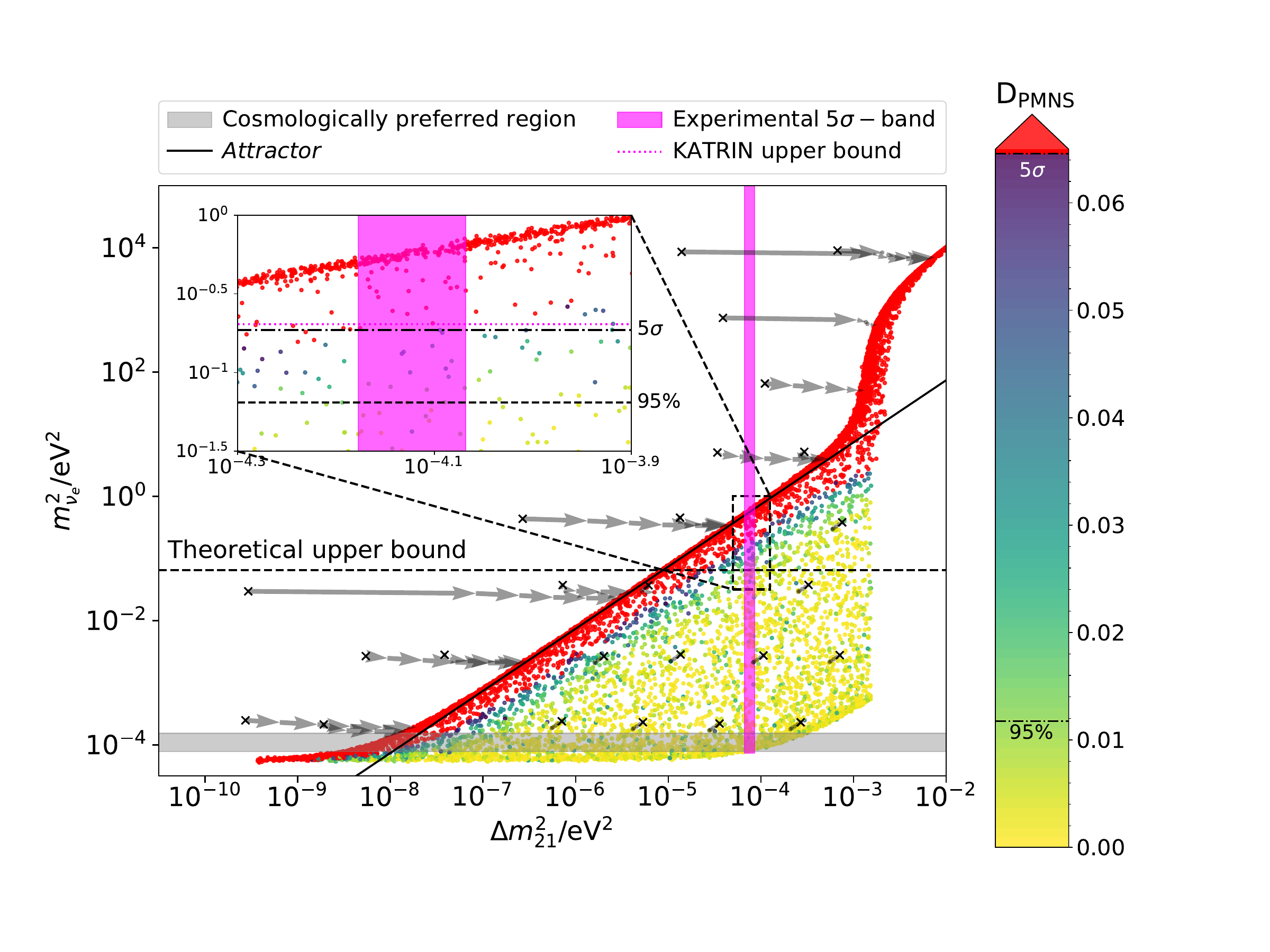}
\end{center}
\caption{\label{fig:AS} 
The analogue of Fig.~\eqref{fig:SM} for the Asymptotically Safe Standard Model. Crucially, the attractor (black line) is lower than the corresponding SM case, providing lower theoretical bounds for the effective neutrino mass. Now, the KATRIN bound is nearly indistinguishable from the boundary of the $5\sigma$-region, while the stricter theoretical bound corresponding to a $95\%$ confidence level is lower, at $m_{\nu_e} \lesssim 0.25 \;\rm eV $. This bound is lower than the projected sensitivity of KATRIN at $\sim 0.3 \rm eV$~\cite{KATRIN:2024cdt} and can be probed by next-generation neutrino experiments \cite{Project8:2017nal,Stachurska:2023ufl,Amad:2024jod,PTOLEMY:2019hkd,Schlosser:2025vla,Alpert:2025tqq,ECHo:2025ook}.}
\end{figure}

A conservative framework for quantum gravity, which avoids exotic new ingredients, is asymptotic safety \cite{Weinberg:1980gg, Reuter:1996cp, Reuter:2001ag}, reviewed in \cite{Eichhorn:2023xee, Eichhorn:2026uqj}. It solves the infamous problem of perturbative non-renormalizability of quantum gravity \cite{tHooft:1974toh,Goroff:1985sz,vandeVen:1991gw} by generalizing the concept of asymptotic freedom to asymptotic safety \cite{Weinberg:1980gg}. An asymptotically safe theory is safe from divergences at high energies just like an asymptotically free one, but retains non-zero couplings.
This framework is applicable to the SM with gravity \cite{Dona:2013qba} and enables us to add radiative corrections from quantum gravity with standard quantum-field theoretic techniques. 
It has already led to a prediction for the Higgs mass \cite{Shaposhnikov:2009pv}, predating the experimental discovery \cite{ATLAS:2012yve,CMS:2012qbp}. This prediction is compatible with experiment within the experimental uncertainties for all SM parameters. In addition, a calculation of the top quark mass \cite{Eichhorn:2017ylw}, the bottom mass \cite{Eichhorn:2018whv} and the mixing angles in the quark sector \cite{Eichhorn:2025sux} are all compatible with measured values, albeit with large theoretical uncertainties.
The resulting theory which contains the SM in addition to gravity is called the \emph{asymptotically safe Standard Model}.
We provide a more technical summary of the framework in App.~\ref{sec:ASrenorm}.
For our purposes, its salient features are that a variant of Eq.~\eqref{eq:electronnumassbound} persists, because the quantum fluctuations of all SM fields remain active beyond the Planck scale, and the tau Yukawa coupling remains nonzero until a higher effective cutoff scale. This results in the analogue of Eq.~\eqref{eq:numericalSM}, namely
\begin{equation}
m_{\nu_e}^2 = 10^{3.86} \Delta m_{12}^2. \label{eq:masscorrelation_numerical_ASSM} 
\end{equation}
Thus, the strict bound on the absolute neutrino mass scale (cf.~black line in Fig.~\ref{fig:AS}) is significantly lower in the asymptotically safe SM than it is without gravity. This results in $m_{\nu_e} <0.75 \, \rm eV$.

The configuration of neutrino mixing angles is not radiatively stable in the region currently probed by KATRIN. 
Instead, the $95\%$-sigma region for radiative stability of the mixing angle configuration is bounded from above by
\begin{equation}
m_{\nu,\text{ASSM}}^{(95\%)}\lesssim 0.25\,\text{eV}.
\end{equation}
Strikingly, this upper bound is below the projected sensitivity of KATRIN, leading us to the expectation of a null result by KATRIN under the assumptions of our analysis. 
Next-generation experiments, such as Project~8~\cite{Project8:2017nal,Stachurska:2023ufl}, QTNM~\cite{Amad:2024jod}, PTOLEMY~\cite{PTOLEMY:2019hkd}, the proposed KATRIN++ programme~\cite{Schlosser:2025vla}, and future developments of HOLMES \cite{Alpert:2025tqq} and ECHo \cite{ECHo:2025ook}, target the sub-$eV$ range; opening up the possibility to confront our expectation from quantum gravity with observational data. 
Another null result is predicted for neutrino-less double-beta decay, because our setup by construction prohibits this decay. Also this expectation will be tested by ongoing and future experiments \cite{Gomez-Cadenas:2023vca,Dolinski:2019nrj,KamLAND-Zen:2024eml,LEGEND:2025jwu,CUORE:2021mvw}.
In summary, ongoing and future experiments in the neutrino-sector provide insight into the quantum nature of gravity. They do so despite the gap in scales between the Planck scale and the neutrino mass scale. We bridge this gap through the accumulated effect of radiative corrections, which shape properties of the SM in dependence on properties of gravitational, beyond-SM, effects.

\section{Discussion}
\label{sec:discussion}

We discover a new mechanism that limits the neutrino mass within the minimal Dirac extension of the Standard Model. We adopt a perspective in which radiative corrections in the neutrino sector take center stage. Despite the smallness of parameters, such as neutrino Yukawa couplings, we discover that radiative corrections have a major impact on the system. They result in constraints interconnecting the mixing angles, mass splittings and absolute neutrino mass scale. 
Using all available experimental data on mixing angles and mass splittings, we find an upper bound on the electron neutrino mass of
$m_{\nu_e}<m_{\nu,\text{SM}}^{(95 \%)}=0.55\, \rm eV$. Here, the 95 \% refers to our quantification of radiative stability in the presence of experimentally excluded attractor solutions, see App.~\ref{sec:quantitativeprescription}. The quantitative value of the bound changes, depending on the amount of fine-tuning one is willing to accept; for a larger amount of fine-tuning, the upper bound becomes less strict.

From a theoretical perspective, this result explains why a low absolute neutrino mass scale is necessary, given the observed mass splittings. We find an interplay between a high cutoff scale and a low neutrino mass scale: just like for the Seesaw mechanism \cite{Minkowski:1977sc, Gell-Mann:1979vob, Yanagida:1979as, Glashow:1979nm, Mohapatra:1979ia, Schechter:1981cv, King:2003jb}, the higher the high scale, the lower the low scale. As a major difference, our newly discovered mechanism does not require very massive right-handed neutrinos. Instead, it only relies on accounting for radiative corrections from known degrees of freedom.

From an observational perspective, our results serve as an a-posteriori explanation of why experimental searches~\cite{Belesev:1995sb,Kraus:2004zw,PhysRevD.84.112003,KATRIN:2019yun,KATRIN:2021uub,KATRIN:2024cdt,Alpert:2025tqq,ECHo:2025ook} 
have not discovered an electron neutrino mass at higher values. \newline

In turn, the compatibility of our upper bound, $m_{\nu_e}<m_{\nu,\text{SM}}^{(95 \%)}=0.55\, \rm eV$ with experimental results supports our line of reasoning which focuses on radiative corrections. This motivates us to also consider a setting in which radiative corrections from all known fundamental interactions are included. Therefore, we study the fate of this bound in the Asymptotically Safe SM, which includes the gravitational interaction.  
The Asymptotically Safe SM is a quantum-field-theoretic framework for quantum gravity, which enables us to incorporate gravitational radiative corrections in our setting. 

Because radiative corrections accumulate over a larger range of scales, starting beyond the Planck scale, the upper bound strengthens. The resulting value, based on the criterion detailed in App.~\ref{sec:quantitativeprescription}, is 
\begin{equation}
m_{\nu_e}< m_{\nu,\text{ASSM}}^{(95 \%)}= 0.25\,\text{eV}.
\end{equation}
This bound can be tested by next-generation experiments~\cite{Project8:2017nal,Stachurska:2023ufl,Amad:2024jod,PTOLEMY:2019hkd,Schlosser:2025vla,Alpert:2025tqq,ECHo:2025ook}. 
The following conclusions may be drawn from future experimental results: 
\begin{enumerate}
\item[1)] If an electron-neutrino mass is measured that lies above this bound, this particular form of the Asymptotically Safe SM is fine-tuned and thus theoretically disfavored.  
\item[2)] Another, asymptotically safe UV theory with gravity, in which all Yukawa couplings in the SM become asymptotically free under the impact of quantum gravity \cite{Pastor-Gutierrez:2022nki}, is not disfavored. Our method generalizes to this setting, and, because the tau Yukawa coupling is close to zero nearly everywhere above the Planck scale in this setting, the resulting bounds essentially agree with those derived within the SM. 
\item[3)] If neutrino-less double beta decay is discovered \cite{Bilenky:1987ty,Avignone:2007fu,Vergados:2012xy,Gomez-Cadenas:2023vca,Dolinski:2019nrj,KamLAND-Zen:2024eml,LEGEND:2025jwu,CUORE:2021mvw}, the setting we consider here is ruled out. This includes the Asymptotically Safe SM with Dirac masses, although it does not automatically rule out an asymptotically safe ultraviolet completion of a beyond Standard Model theory (e.g., with a large Majorana mass term) with gravity.
\end{enumerate}
Thus, future neutrino experiments \cite{Project8:2017nal,Stachurska:2023ufl,Amad:2024jod,PTOLEMY:2019hkd, Schlosser:2025vla,Alpert:2025tqq,ECHo:2025ook}
can contribute to elucidating aspects of quantum gravity. No neutrino experiment can uniquely pinpoint a quantum theory of gravity, given the gap in scales between the Planck scale and the neutrino mass scale. Nevertheless, we find that neutrino experiments can disfavor some frameworks for quantum gravity over others. Given the lack of experimental insight into quantum gravity, we consider this an important step forward.

\newpage 
\appendix
\section*{Methods}

Our analysis and results in Sec.~\ref{sec:upperboundsec} are based on analytical expressions for the effect of radiative corrections in the Standard Model (SM) and beyond. Radiative corrections are encoded in beta functions $\beta_{g}$, which capture the dependence of couplings on the Renormalization Group (RG) scale $k$. Beta functions describe the scale derivatives of couplings, $\beta_{g} = k\partial_k\, g$, giving rise to coupled differential equations.
In this work, we extract the resulting $k$- dependence of the couplings  -- the RG flow -- through a combination of analytical asymptotic analysis, together with numerical integrations.

The rest of this paper is organized as follows: In Sec.~\ref{app:flowequations}, we present the flow equations for the full Standard Model at one-loop order that are used throughout this paper. 
We also introduce the asymptotically safe Standard Model which includes quantum gravitational contributions. In Sec.~\ref{app:attractorsGen}, we describe the two attractors that provide the mechanisms for the upper bounds of the effective electron neutrino mass, both for the SM and its asymptotically safe counterpart.

\section{Radiative corrections to neutrino parameters in the Standard Model and beyond}
\label{app:flowequations}

The RG flow of the SM neutrino sector is governed by the beta functions of the respective Yukawa couplings $y_{\nu_i}$ (for the neutrinos, i.e., $i=1,2,3$) and $y_{\ell}$ (for the charged leptons, i.e., $\ell=e,\mu,\tau$) and of the mixing-matrix elements $U_{\ell i}$ of the PMNS matrix. 
These RG flow equations also depend on the Yukawa couplings $y_q$ of the quarks, with  $q=u,d,c,s,t,b$, as well as the SU(2) gauge coupling  $g_2$ and the hypercharge coupling  $g_Y$.
 In turn, there is a contribution of the neutrino sector to the RG flow equations of the quark Yukawa couplings. However, for the regime that we are interested in, in which neutrinos are significantly lighter than quarks, these contributions are negligible. Thus, the RG flow equations for the quark Yukawa couplings and the gauge couplings have the same solution throughout, which we determine using the observationally determined values from \cite{ParticleDataGroup:2026mpi}, together with matching prescriptions and a translation of running to pole masses as in \cite{Huang:2020hdv}.
Throughout this paper, we work with one-loop beta functions, which is sufficient for our purposes, where two-loop effects are small \cite{Alkofer:2020vtb}. 

 At 1-loop, the neutrino Yukawa couplings evolve according to~\cite{Cheng:1973nv,Machacek:1983fi,Machacek:1983tz}
\begin{align}\label{eq:yukawabetas}
    \beta_{y_{\nu_i}}^{\rm SM} &=\frac{y_{\nu_i}}{16\pi^2} \bigg[\frac{3}{2}y_{\nu_i}^2 +3 \sum_{q}y_{q}^2 + \sum_{\ell}y_{\ell}^2 + \sum_{j} y_{\nu_j}^2 -\left(\frac{3}{4} g_Y^2 +\frac{9}{4}g_2^2 
    \right) -\frac{3}{2} \sum_{\ell} y_{\ell}^2 |U_{\ell i}|^2\bigg]\,\,.
\end{align}
In this expression, we find the PMNS mixing matrix elements. For Dirac neutrinos, the unitary PMNS matrix $U$ has 4 independent matrix elements. These can be parametrized using three angles $ \theta_{12},\theta_{23},\theta_{13}\in[0 \degree, 90 \degree]$ and one CP-violating phase~$\delta_\text{CP}$, i.e.,
\begin{align}
    \begin{pmatrix}
        U_{e1} & U_{e2} & U_{e3} \\ 
        U_{\mu1} & U_{\mu2} & U_{\mu3} \\
        U_{\tau1} & U_{\tau2} & U_{\tau3} 
    \end{pmatrix} = \begin{pmatrix}
        c_{12}c_{13} & s_{12}c_{13} &  s_{13}e^{-i\delta_\text{CP}} \\ 
        -s_{12}c_{23} -c_{12}s_{23}s_{13}e^{i\delta_\text{CP}}  & c_{12}c_{23} -s_{12}s_{23}s_{13} e^{i\delta_\text{CP}}  &  s_{23}c_{13} \\
        s_{12}s_{23} - c_{12}c_{23}s_{13}e^{i\delta_\text{CP}}  & -c_{12}s_{23} -s_{12}c_{23}s_{13}e^{i\delta_\text{CP}} & c_{23}c_{13}
    \end{pmatrix},
\end{align}
where $s_{12} = \sin(\theta_{12})$, $s_{23} = \sin(\theta_{23})$, and $s_{13} = \sin(\theta_{13})$.

The relation of angles, extracted from experimental data \cite{ParticleDataGroup:2026mpi} to magnitudes of matrix elements is given by:\footnote{The angles and phase are restricted to the intervals $\theta\in [0\degree,90\degree]$ and $\delta_\text{CP}\in\left[0,2\pi\right)$, respectively.
The interval for $\delta_\text{CP}$ consists of two intervals, each of which is closed under the RG flow, namely $\delta_{\rm CP}\in\left[0,\pi\right)$ or $\delta_{\rm CP}\in\left[\pi,2\pi\right)$. The parameterization in terms of magnitudes of matrix elements does not distinguish these two intervals.
The sign of the Jarlskog invariant \cite{Jarlskog:1985ht} determines which of these intervals one is in, and will be determined by future observations.  
For our purpose, this ambiguity is not an issue, because little is known about the CP-violating phase from observations \cite{Esteban:2024eli,ParticleDataGroup:2026mpi,Capozzi:2025wyn}.}
\begin{eqnarray}
\theta_{12} &=& \arctan \sqrt{\frac{|U_{e2}|^2}{|U_{e1}|^2}},\\
\theta_{13}&=& \arccos \sqrt{|U_{e1}|^2+|U_{e2}|^2 },\\
\theta_{23}&=& \arcsin \sqrt{\frac{1-|U_{\mu1}|^2- |U_{\mu1}|^2 }{|U_{e1}|^2+|U_{e2}|^2}},\\
\delta_\text{CP} &=& \arccos \frac{\delta_1}{2 \sqrt{\delta_2}},
\end{eqnarray}
with
\begin{eqnarray}
\delta_1&=& (|U_{e1}|^2+|U_{e2}|^2)^2 |U_{\mu1}|^2 -|U_{e2}|^2(|U_{e1}|^2+|U_{e2}|^2+|U_{\mu1}|^2+|U_{\mu1}|^2-1)\nonumber\\
&{}&- |U_{e1}|^2(1-|U_{\mu1}|^2-|U_{\mu1}|^2)(1-|U_{e1}|^2-|U_{e2}|^2),\\
\delta_2&=& |U_{e1}|^2|U_{e2}|^2\left(1-|U_{e1}|^2-|U_{e2}|^2\right)\left(1-|U_{\mu1}|^2-|U_{\mu1}|^2\right)\cdot\nonumber\\
&{}& \cdot \left(|U_{e1}|^2+|U_{e2}|^2+|U_{\mu1}|^2+|U_{\mu1}|^2-1\right).
\end{eqnarray}

We study the flow of the PMNS matrix in terms of the four squares of the magnitudes $|U_{e1}|^2,|U_{e2}|^2,|U_{\mu1}|^2,|U_{\mu1}|^2$. No further independent matrix elements exist due to the unitarity of the PMNS matrix. The advantage of working with the matrix elements, rather than the angles, is that the flow equations are relatively simple polynomials. 
In our system without Majorana mass terms, these are~\cite{Ma:1979cw,Pendleton:1980as,Hill:1980sq,Alkofer:2020vtb}
\begin{align}
    \beta_{|U_{\ell i}|^2}^{\rm SM}
    &=
    -\frac{3}{2}\frac{1}{16\pi^2}
    \Bigg[
        \sum_{\tilde{\ell},\,j\neq i}
        \frac{y_{\nu_i}^2+y_{\nu_j}^2}
             {y_{\nu_i}^2-y_{\nu_j}^2}\,
        y_{\tilde{\ell}}^2\,
        \left[
            U_{\ell j}U_{\tilde{\ell} j}^{\ast}
            U_{\tilde{\ell}i}U_{\ell i}^{\ast}
            +U_{\ell j}^{\ast}U_{\tilde{\ell}j}
            U_{\tilde{\ell}i}^{\ast}U_{\ell i}
        \right]
\notag\\&\quad\quad\quad
        +
        \sum_{j,\,\tilde{\ell}\neq \ell}
        \frac{y_{\tilde{\ell}}^2+y_{\ell}^2}{y_{\ell}^2-y_{\tilde{\ell}}^2}\,
        y_{\nu_j}^2\,        
        \left[
            U_{\ell j}U_{\tilde{\ell}j}^{\ast}
            U_{\tilde{\ell}i}U_{\ell i}^{\ast}
            +U_{\ell j}^{\ast}U_{\tilde{\ell}j}
            U_{\tilde{\ell} i}^{\ast}U_{\ell i}
        \right]
    \Bigg]\;.
    \label{eq:PMNS-beta_short}
\end{align}
The full expression in terms of angles can be found in~\cite{Balzereit:1998id,Dolan:2026gvw} and results in the limit of large $y_{\tau}$ can be found in \cite{Lindner:2005as,Ohlsson:2013xva}. 

\subsection{Asymptotically safe Standard Model}\label{sec:ASrenorm}
The RG flow of the SM extends from the Planck scale $\Lambda_\text{Planck}=10^{19}\,\text{GeV}$ down to experimentally accessible scales.\footnote{Often, one considers the RG flow \emph{towards} higher energies. This is not the physical direction of the RG flow, because it encodes how macroscopic (low-energy) physics emerges from microscopic (high-energy) physics. In many cases, the direction of the RG flow is not important. In our setting, where results hinge on attractors, it is crucial to follow the RG flow in its correct direction. Otherwise, what is an automatic RG flow towards an attractor in the IR, looks like a highly special RG flow when reversed and followed into the UV.} Starting from an even more fundamental theory beyond the Planck scale, we consider the asymptotically safe Standard Model, see \cite{Eichhorn:2022jqj,Eichhorn:2023xee,Eichhorn:2026uqj} for reviews. In the asymptotically safe Standard Model, the gravitational interaction is included on par with the other fundamental interactions of the SM. It is treated through a quantum field theory of the metric, resulting in gravitons. The gravitational interaction remains under control at very high energies, because it is bounded by an ultraviolet fixed point~\cite{Weinberg:1980gg,Reuter:1996cp}, see~\cite{Niedermaier:2006wt,Reuter:2012id, Eichhorn:2018yfc,Pereira:2019dbn,Pawlowski:2020qer, Bonanno:2020bil, Pawlowski:2023gym,Saueressig:2023irs,Basile:2024oms,Eichhorn:2026uqj} for reviews. This fixed point is known as the Reuter fixed point \cite{Reuter:1996cp,Souma:1999at, Reuter:2001ag,Litim:2003vp,Codello:2008vh, Manrique:2011jc,Benedetti:2009rx,Falls:2013bv, Gies:2016con,Denz:2016qks, Fehre:2021eob, DAngelo:2023wje,Knorr:2026jcg, Assant:2026dca}. It persists, when SM matter content is added \cite{Dona:2013qba,Meibohm:2015twa,Biemans:2017zca,Christiansen:2017cxa, Alkofer:2018fxj,Wetterich:2019rsn} and causes a scale-invariant regime for the SM matter couplings~\cite{Shaposhnikov:2009pv,Harst:2011zx, Eichhorn:2017ylw, Eichhorn:2017lry, Eichhorn:2018whv}. 
Gravitational fluctuations do not distinguish quarks from leptons, nor different flavors from each other. Therefore, all Yukawa couplings receive the same contribution from gravitational fluctuations. Similarly, gravity is ``blind'' to the choice of gauge group, resulting in one contribution for all three gauge couplings. Thus, the effects of gravitational quantum fluctuations are conveniently parameterized at leading order by three contributions: one for all gauge couplings $f_g$, one for all Yukawa couplings $f_y$, and one for the scalar Higgs potential $f_\lambda$. 
Quantitative studies of these contributions have been obtained in~\cite{Pastor-Gutierrez:2022nki,deBrito:2022vbr,Daum:2009dn,Daum:2010bc,Harst:2011zx,Folkerts:2011jz,Christiansen:2017cxa,Eichhorn:2017lry,Christiansen:2017gtg,DeBrito:2019gdd,Eichhorn:2019yzm,Eichhorn:2021qet},~\cite{Oda:2015sma,Eichhorn:2016esv,Eichhorn:2017eht,Hamada:2017rvn,deBrito:2022vbr}, and~\cite{Eichhorn:2020sbo,Eichhorn:2017ylw,Oda:2015sma,Hamada:2017rvn,Narain:2009fy,Labus:2015ska,Percacci:2015wwa,Eichhorn:2017als,Pawlowski:2018ixd,Wetterich:2019rsn,Eichhorn:2025ezh}, respectively. 

Here, we follow the strategy of~\cite{Eichhorn:2018whv} (see also~\cite{Reichert:2019car,Kowalska:2020zve,Alkofer:2020vtb, Kowalska:2022ypk,Eichhorn:2022vgp,Boos:2022jvc,Kotlarski:2023mmr,Chikkaballi:2023cce,deBrito:2023ydd,Chikkaballi:2025pnw,Eichhorn:2025sux,Carone:2025wjw,Muursepp:2026esk}) and fix the values of $f_g$, $f_{y}$ and $f_{\lambda}$ by demanding agreement with the central values of the Abelian gauge coupling, the top-quark mass, and the Higgs quartic coupling, respectively.
This results in a concrete realization of the asymptotically safe Standard Model (ASSM) in which the SM emerges from its UV completion along a cascade of several scaling regimes~\cite{Eichhorn:2025sux}.\footnote{Other UV completions with asymptotically safe gravity may also be realized, where all SM matter couplings are asymptotically free (not safe) \cite{Pastor-Gutierrez:2022nki}. These are generally less predictive and we comment on implications for neutrino masses in the discussion, see Sec.~\ref{sec:discussion}.} In particular, the choice of $f_{\lambda}$, $f_g$ and $f_{y}$   translates into predictions of the Higgs mass \cite{Shaposhnikov:2009pv}, U(1) gauge coupling \cite{Harst:2011zx, Eichhorn:2017lry}, top-quark mass \cite{Eichhorn:2017ylw}, bottom-quark mass \cite{Eichhorn:2018whv} and relations between CKM matrix elements \cite{Eichhorn:2025sux}.

For neutrino and lepton Yukawas, i.e., $y_{\nu_i}$ with $i=1,2,3$ and $y_{\ell}$ with $\ell=e,\mu,\tau$, the gravitational contribution manifests as
\begin{align}
    \beta_{y_{\nu_i}} &= \beta_{y_{\nu_i}}^\text{SM} - f_y\,y_{\nu_i}\,\theta(k - \Lambda_\text{Planck}) 
    \;,
    \\    
    \beta_{y_{\ell}} &= \beta_{y_{\ell}}^\text{SM} - f_y\,y_{\ell}\,\theta(k - \Lambda_\text{Planck}) 
    \;,
\end{align}
see~\cite{Eichhorn:2025sux} for the full set of beta functions. Herein, the theta-function approximates the decoupling of gravitational fluctuations which is in more detail described by a power-law; in practice, a theta-function provides a quantitatively robust approximation \cite{Eichhorn:2017ylw}.

The resulting RG flow connects physics at transplanckian scales (i.e., microscopic physics) to physics at experimentally accessible scales. In effect, this increases
the interval of RG scales over which radiative corrections can accumulate, i.e., allows to formally remove the cutoff $\Lambda_{\rm UV}\rightarrow\infty$. In the process of removing the cutoff, the integrated effect of radiative corrections asymptotes to a finite value.
As an example of this finiteness, in Fig.~\ref{fig:AsymptoticASSM}, we show how $\epsilon_{21}$ accumulates along the UV-complete RG flow.

\section{Attractors of the Renormalization Group flow}\label{app:attractorsGen}
Our upper bound on the electron neutrino mass is the consequence of two attractors of the RG flow. The simplest form of attractors are RG fixed points, see~\ref{sec:fixed-points}, where, in particular, we discuss the PMNS fixed-point attractor that is incompatible with observational data. More complicated forms, that also play a role in our setting, are discussed in~\ref{sec:Nordicwalking}. Finally, we come back to the three alternatives (a)-c), discussed in the main text) on how to avoid an observationally incompatible attractor. In~\ref{sec:PMNS-mechanism-details}, we detail the corresponding quantitative criterion.

\subsection{Renormalization Group fixed points}
\label{sec:fixed-points}
Here, we review the simplest form of attractors, namely fixed points. For an abstract system of couplings $g_i$, $i = 1, \dots, N$, the beta functions are denoted $ \beta_{g_i}=k \partial_k g_i $. 
 The RG fixed points are points, $\vec{g}_*$, at which all beta functions have zeros
\begin{eqnarray}
    \beta_{g_i}\big|_{\vec{g}_{*}} = 0 \;\;, \forall i \;.
\end{eqnarray}
Such fixed points can serve as attractors, or can have mixed properties, in which they are attractive for some couplings, but repulsive for others. To make this determination, one considers the RG flow close to the fixed point, where an expansion to linear order in the couplings is a good approximation.
Concretely, we write
\begin{eqnarray}\label{eq:linearization}
      \beta_{g_i} = \sum_j \frac{\partial \beta_{g_i}}{\partial g_j} \bigg|_{\vec{g}_*}\left(g_j - g_{j*}\right) + \mathcal{O}\left(\left(g_i - g_{i*}\right)^2\right) \;,
\end{eqnarray}
where $M_{ij} \equiv \frac{\beta_{g_i}}{\partial g_j} \big|_{\vec{g}_*}$ is an $N\times N$ matrix, called the stability matrix. The stability matrix is not necessarily diagonal. Its eigenvalues $-\theta_I$ determine 
whether the fixed point can serve as an attractor. This can be seen by a change of basis from ${g_1,\dots,g_n}$ to its eigenvector basis $V_1,\dots,V_n$, in which the linearized system of equations can be solved. The linearized solution can be written as
\begin{eqnarray}
    g_{i}(k) = g_{i*} + \sum_I c_I V_i^I \left(\frac{k}{k_0}\right)^{-\vartheta_I}\;,\label{eq:FPscaling}
\end{eqnarray}
where $k_0$ is a chosen reference scale, e.g., $171\;\rm GeV$, and $c_I$ are the integration constants determined by the initial conditions. The stability properties of the fixed point $\vec{g}_*$ are now manifest: 1) If $Re\left[\vartheta_I\right] > 0$, then radiative corrections drive the flow away from the fixed point along the direction of $V^I$. Such a direction is called relevant. 2) If $Re\left[\vartheta_I\right] < 0$, then radiative corrections drive the flow towards the fixed point along the direction of $V^I$. Such a direction is called irrelevant. Along such a direction, a fixed point serves as an attractor of the RG flow.  3) If $Re\left[\vartheta_I\right] = 0$, then the eigendirection $V^I$ is marginal and higher-orders in Eq.~\eqref{eq:linearization} are needed to determine stability. 

\subsubsection{No-mixing configuration as a fixed-point attractor}\label{sec:FixedPointAttractor}

The flow equations for the matrix elements admit six analytically known fixed points. These fixed points are independent of the values of the Yukawa couplings \cite{Alkofer:2020vtb}. The most directly interpretable fixed-point configuration is

\begin{align}
    &U_{\star}^1 =\begin{pmatrix}
        1 & 0 & 0 \\ 
        0 & 1 & 0 \\
        0 & 0 & 1
    \end{pmatrix}.\label{eq:diagonalattractor}
 \end{align}
 This corresponds to no mixing between flavor and mass eigenstates. The corresponding angles are given by
 \begin{equation}
    U^1_{\ast} \rightarrow \left(\theta_{12},\theta_{23},\theta_{31}\right) = \left(0,0,0\right), 
 \end{equation}
 and a CP-violating phase of either $\delta_{\rm CP}=0$ or $\delta_{\rm CP}= \pi$.
 It turns out that the other five fixed points describe the same physical situation in disguise: upon relabelling of the flavor indices, they can all be brought into a form identical to Eq.~\eqref{eq:diagonalattractor}.\footnote{In detail, these fixed-point configurations are
 \begin{align}
U_{\ast}^2 =  \begin{pmatrix}
         0 & 1 & 0 \\
         1 & 0 & 0 \\ 
         0 & 0 & 1
    \end{pmatrix} \;,\,\,U_{\star}^3 =\begin{pmatrix}
        0 & 1 & 0 \\ 
        0 & 0 & 1 \\
        1 & 0 & 0
    \end{pmatrix} \;,\,\,
    U_{\ast}^4 =  \begin{pmatrix}
         1 & 0 & 0 \\
         0 & 0 & 1 \\ 
         0 & 1 & 0
    \end{pmatrix} \;,\,\, U_{\star}^5 =\begin{pmatrix}
        0 & 0 & 1 \\ 
        1 & 0 & 0 \\
        0 & 1 & 0
    \end{pmatrix} \;,\,\, U_{\star}^6 =  \begin{pmatrix}
         0 & 0 & 1 \\
         0 & 1 & 0 \\ 
         1 & 0 & 0
    \end{pmatrix} \;,
\end{align}
with the following correspondence to angle parameters \cite{Dolan:2026gvw} (for the fixed-point values $\delta_{\rm CP} = 0,\pi$):
\begin{eqnarray}
U^2_{\ast} \rightarrow \left(\theta_{12},\theta_{23},\theta_{31}\right) &=& \left(\frac{\pi}{2},0,0\right)\;,\quad
    U^3_{\ast} \rightarrow \left(\theta_{12},\theta_{23},\theta_{31}\right) = \left(\frac{\pi}{2},\frac{\pi}{2},0\right) \nonumber\\
    U^4
    _{\ast} \rightarrow \left(\theta_{12},\theta_{23},\theta_{31}\right) &=& \left(0,\frac{\pi}{2},0\right)\;,\quad
    U^5_{\ast} \rightarrow \left(\theta_{12},\theta_{23},\theta_{31}\right) = \bigg\{ \begin{matrix}
        \left(\frac{\pi}{2},0,\frac{\pi}{2}\right) \\ 
        \left(0,\frac{\pi}{2},\frac{\pi}{2}\right)
    \end{matrix}\;,\nonumber\\
    U^6_{\ast} \rightarrow \left(\theta_{12},\theta_{23},\theta_{31}\right) &=& \bigg\{\begin{matrix}
    \left(0,0,\frac{\pi}{2}\right) \\ 
    \left(\frac{\pi}{2},\frac{\pi}{2},\frac{\pi}{2}\right)
    \end{matrix}\;.
\end{eqnarray}
All these fixed points correspond to no mixing between flavor and mass eigenstates and are equivalent upon a relabelling of the flavor indices.} 
Of course, such a relabelling must not be done during the RG flow; therefore, once the ``labels'' of all fields are fixed, the configurations $U_{\ast}^i$ correspond to distinct physical situations.
The no-mixing fixed point persists at the non-perturbative level \cite{Dolan:2026gvw} and at all orders in perturbation theory \cite{Dolan:2026vio}.
    
We now review the result that the diagonal configuration in Eq.~\eqref{eq:diagonalattractor} is an attractor. This result has previously been obtained in~\cite{Pendleton:1980as,Hill:1980sq,Alkofer:2020vtb,Dolan:2026gvw}.
    
The stability properties of the fixed points for $U$ depend on the relative sizes of the Yukawa couplings. We consider the experimentally determined sizes for the Yukawa couplings of the charged leptons. For these values, it is an excellent approximation to work in the \emph{heavy-tau limit}, in which 
    \begin{eqnarray}\label{eq:leptonhierarchy}
        y_{\tau} \gg y_{\mu} , y_{e}\;.
    \end{eqnarray}
This holds throughout all RG flows considered in our work.

Given that the masses and the mass differences of the charged leptons are orders of magnitude larger than the ones for neutrinos, and with a significant hierarchy between them, the following relation holds throughout the RG flow starting all the way at the Planck scale: 
    
\begin{align}\label{eq:mainapprox}
        \frac{m_{\nu_i}^2 + m_{\nu_j}^2}{m_{\nu_i}^2- m_{\nu_j}^2} m_{\hat{\ell}
        } \gg  \frac{m_{\ell}^2 + m_{\tilde{\ell}}^2}{m_{\ell}^2- m_{\tilde{\ell}}^2} m_{\nu_k}\;\;, \ell,\tilde{\ell},\hat{\ell} =e,\mu,\tau\;,\;k,i,j = 1,2,3 
    \end{align}
    
In this regime, the linearization of the RG evolution of the PMNS matrix around its diagonal fixed point $U_{\star}^1$ is governed by the scaling exponents (approximate critical exponents):
    
\begin{equation}\label{eq:critexpdiag}
\left(\vartheta_1,\vartheta_2,\vartheta_3,\vartheta_4\right) \approx \left(\frac{-3 y_{\mu}^2 }{8 \pi ^2 }\frac{m_{\nu_1}^2}{\Delta m_{21}^2},\frac{-3 y_{\tau}^2}{8 \pi ^2}\frac{m_{\nu_1}^2}{\Delta m_{32}^2},\frac{-3 y_{\tau}^2}{8 \pi ^2}\frac{m_{\nu_1}^2} {\Delta m_{32}^2},\frac{-3 y_{\tau}^2}{16 \pi ^2}\frac{m_{\nu_1}^2}{\Delta m_{32}^2}\right) \;.
    \end{equation}
These values are all negative. From Eq.~\eqref{eq:FPscaling}, we know that the RG flow therefore approaches the diagonal configuration from all directions.\footnote{In one of these directions, due to $y_{\mu}^2 \ll y_{\tau}^2$, the flow approaches the diagonal configuration significantly more slowly.}
Consequently, for normal ordering (where $\Delta m^2_{32},\Delta m^2_{21} > 0$), the diagonal fixed point configuration Eq.~\eqref{eq:diagonalattractor} is an attractor, i.e., fully infrared attractive.\footnote{For inverted ordering where $\Delta m^2_{32}< 0$ and $\Delta m^2_{21} > 0$, the diagonal fixed point becomes radiatively unstable, if the ratios $\left|\frac{m_{\nu_1}^2}{\Delta m_{21}^2}\right|$ or $\left|\frac{m_{\nu_1}^2}{\Delta m_{32}^2}\right|$ become large enough. In this case, the radiatively stable fixed point configuration is a permutation of the identity matrix. Specifically, the IR attractive fixed-point configuration is the configuration $U_{\star}^{5}$ with critical exponents
\begin{eqnarray}
\left(\vartheta_1,\vartheta_2,\vartheta_3,\vartheta_4\right) \approx \left(-\frac{3 y_{\mu}^2}{8 \pi ^2}\frac{m_{\nu_1}^2}{\left|\Delta m^2_{31}\right|},-\frac{3 y_{\tau}^2}{16 \pi ^2}\frac{m_{\nu_3}^2}{\left|\Delta m_{32}^2\right|},-\frac{3 y_{\tau}^2}{16 \pi ^2} \frac{m_{\nu_3}^2}{\Delta m_{21}^2},-\frac{3 y_{\tau}^2}{16 \pi ^2}\frac{m_{\nu_2}^2}{\Delta m_{21}^2}\right) \;,
\end{eqnarray}
at the quasi-degenerate limit $m_{\nu_1} \approx m_{\nu_2} \approx m_{\nu_3}$. In both scenarios the attractor corresponds to a physically equivalent configuration up to relabelling of the flavor indices. Thus, the neutrino mass bound derived by avoiding the no-mixing attractor is the same both for normal ordering and inverted ordering.} The speed of approach to the diagonal configuration is determined by the exponents $\vartheta_{i}$. These exponents can become large for large neutrino masses $m_{\nu_1}^2 \gg 1\;\rm eV^2$ and/or small mass differences $\Delta m_{32}^2, \Delta m_{21}^2 \rightarrow 0$.

\subsection{Renormalization Group attractors from Nordic walking}\label{sec:Nordicwalking}

Fixed points are the simplest type of attractors, but not the only one. More general attractors can occur in systems that exhibit \emph{Nordic walking}~\cite{Hawashin:2023fnu}. Nordic walking is a generalization of walking~\cite{Gorbenko:2018ncu}: A system which exhibits walking has very slowly-evolving couplings, because the beta functions come very close to being zero. In a system which exhibits Nordic walking, the couplings evolve logarithmically, because the beta functions come very close to being constant.
This can be seen from a simple example, in which we consider a coupling $g$, for which the beta function can, for values of the coupling close enough to $g_{\rm NW}$, be approximated by
\begin{equation}
\beta_g\vert_{g_{\rm NW}} =  {\rm C} + \dots.
\end{equation}
Here, $C$ depends on the other couplings in the system. This beta function can be integrated to yield
\begin{equation}
g(k_{\rm IR}) = {\rm C} \ln\left(\frac{\Lambda_{\rm UV}}{k_{\rm IR}} \right) + g(\Lambda_{\rm UV}).
\end{equation}
For a sufficiently large ratio $\frac{\Lambda_{\rm UV}}{k_{\rm IR}}$, the UV initial condition $g(\Lambda_{\rm UV})$ becomes negligible compared to the accumulated effect of radiative corrections. Accordingly, the IR value reaches an attractor that does not depend on the UV initial condition. The location of the attractor in the space of couplings depends on the range of scales over which radiative corrections are accumulated.

This situation can also be generalized to the case, in which $\rm C$ is not (approximately) constant. In this case, the total scale-dependence is no longer logarithmic. As long as  $\rm C$ is a monotonic function of $k_{\rm IR}$, independence from the UV initial conditions is achieved, i.e., the RG flow is caught by a scale-dependent attractor.

There is a substantial difference between the distinct attractor mechanisms: fixed points versus Nordic-walking-attractors.
The location of the attractor itself is a constant for a fixed point, but scale-dependent for our other case.
However, the closeness of approach to a fixed point also depends on the range of scales over which radiative corrections act. Effectively, both mechanisms result in scale-dependent attractors visible in the RG flow.

\subsubsection{Derivation of the Nordic-walking-attractor}
In Figs.~\ref{fig:SM}-\ref{fig:AS}, we show a parameter space which includes quasi-degenerate masses, where $\Delta m_{21}^2\ll m_{\nu_e}^2$. In this part of the parameter space, couplings evolve under the RG flow and accumulate at a line in the $(m_{\nu_e}^2,\Delta m_{21}^2)$ plane.\footnote{The large mass gap, $\Delta m_{32}^2$, is chosen such that in the IR it agrees with its measured value. This is achieved by starting from values somewhat above the measured ones, because the large mass gap decreases slightly under the flow for the cases we consider. Our results do not depend on this choice, as long as the large mass gap is significantly larger than the small one.} This line is a scale-dependent attractor of the type discussed in Sec.~\ref{sec:Nordicwalking}, i.e., the SM neutrino sector realizes Nordic walking in part of its parameter space. The asymptotically safe Standard Model realizes the generalization, in which $\rm C \approx const$ does not hold. We will now derive these results analytically.

\begin{figure}
\centering
\begin{subfigure}[t]{1\textwidth}
        \centering
        \includegraphics[width=1\linewidth]{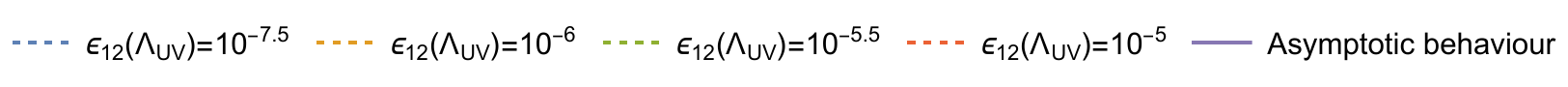}
    \end{subfigure}
\begin{subfigure}[t]{0.49\textwidth}
        \centering
        \includegraphics[width=1\linewidth]{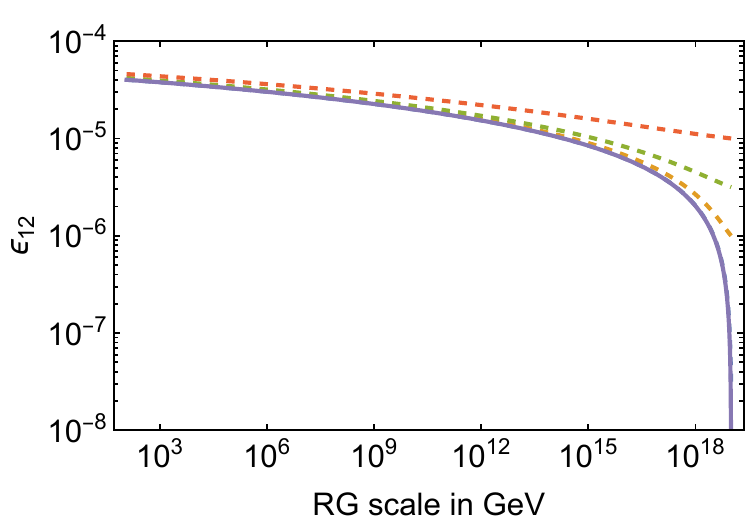}
        \caption{}
        \label{fig:AsymptoticSM}
    \end{subfigure}
    \begin{subfigure}[t]{0.49\textwidth}
        \centering
        \includegraphics[width=1\linewidth]{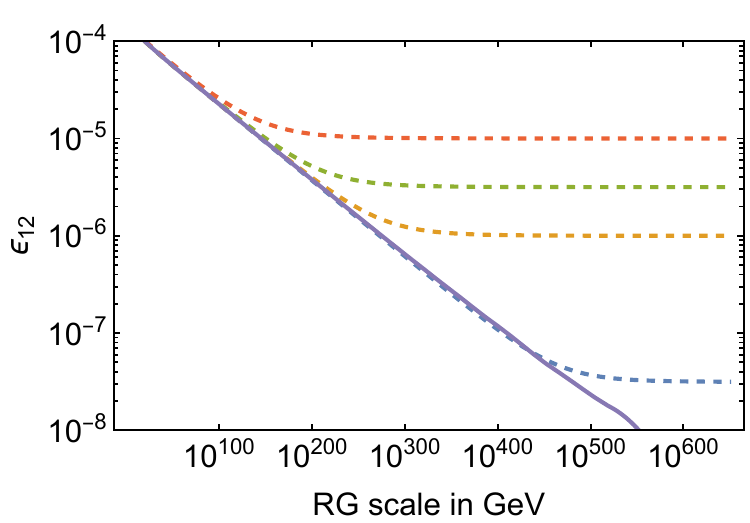}
        \caption{}
        \label{fig:AsymptoticASSM}
    \end{subfigure}
\caption{RG flow of the dimensionless ratio $\epsilon_{12}$ for two different choices of cutoff scale $\Lambda_{\rm UV}$: (a) at the Planck scale $\Lambda_{\rm Planck} = 10^{19} \;\rm GeV$ and, (b) at a trans-Planckian scale $\Lambda_{\rm UV} = 10^{500}\;\rm GeV$. At scales beyond $10^{600}\;\rm GeV$, $y_\tau$ is so small that the flow is negligible and the scale at which the initial value of $\epsilon_{12}$ is set becomes irrelevant.}
\label{fig:Asymptotic}
\end{figure}

To relate the smallest mass difference $\Delta m_{21}^2$ to the mass scale $m_{\nu_1}^2$, we use that for all parameter values in Fig.~\ref{fig:SM}-\ref{fig:AS}, it holds that $m_{\nu_1} \approx m_{\nu_e}$.
This can be seen from the experimental data and the definition of the effective electron neutrino mass,
\begin{eqnarray}
    m_{\nu_e}^2 = m_{\nu_1}^2 + \left(|U_{e2}|^2 + |U_{13}|^2\right) \Delta m_{21}^2 + |U_{13}|^2 \Delta m_{32}^2 \sim m_{\nu_1}^2 + 10^{-5} \;\rm eV^2 \;.
\end{eqnarray}
Thus, we consider the ratio
\begin{align}
    \epsilon_{21}
    \equiv
    \frac{\Delta m_{21}^2}{m_{\nu_1}^2}
    =
    \frac{y_{\nu_2}^2-y_{\nu_1}^2}{y_{\nu_1}^2}\;.
\end{align}
Its RG evolution is given by
\begin{align}
    \partial_t\epsilon_{21}
    \approx - \frac{3}{16\pi^2}\left(1+\epsilon_{21}\right)\sum_{i=e,\mu,\tau}y_i^2\left(|U_{i2}|^2-|U_{i1}|^2\right)\label{eq:eps-beta-approx}\;,
\end{align}
where we used that the neutrino masses are negligibly small compared to the lepton masses, i.e., $y_{\nu_i}\ll y_{\ell}$. Next, we use dominance of the tau-Yukawa coupling, i.e., $y_{\tau}\gg y_{\mu}\gg y_e$. The coefficient of $y_{\tau}$, i.e., the differences of PMNS matrix elements that enter Eq.~\eqref{eq:eps-beta-approx} are all 
$\mathcal{O}$(1) for the part of parameter space that we are interested in. Thus, tau-dominance holds for the flow of $\epsilon_{21}$,
\begin{align}\label{eq:system1}
     \partial_t\epsilon_{21} &\approx - \frac{3 y_{\tau}^2}{16\pi^2}\left(1+\epsilon_{21}\right) \left(|U_{\tau 2}|^2 - |U_{\tau 1}|^2\right).
 \end{align}    
It holds by unitarity of the PMNS matrix that
\begin{align}\label{eq:usefulrelations}
    \partial_t \left(|U_{\tau 2}|^2 - |U_{\tau 1}|^2 \right)= 2 \partial_t \left(|U_{e1}|^2 + |U_{\mu1}|^2\right) = - 2 \partial_t \left(|U_{e2}|^2 + |U_{\mu2}|^2\right)\;.
\end{align}
We define $A = |U_{e1}|^2 + |U_{\mu1}|^2$, and arrive at
\begin{align}\label{eq:epsilon}
    \partial_t\epsilon_{21} &= - \frac{3 y_{\tau}^2}{16\pi^2}\left(1+\epsilon_{21}\right) \left(2 A -c_0\right) \;, \\ 
     \partial_t A &=  - \frac{3 y_{\tau}^2}{8\pi^2 \epsilon_{21}} \left(1 - A\right)\left(1 + A - c_0\right)\label{eq:flowofA}\;,
\end{align}
where we have integrated the right-hand-side in Eq.~\eqref{eq:usefulrelations} and denote the integration constant as
\begin{eqnarray}
    c_0 \equiv \left(|U_{e2}|^2 + |U_{\mu2}|^2 + |U_{e1}|^2 + |U_{\mu1}|^2\right)\bigg|_{\Lambda_{\rm UV}}. 
\end{eqnarray}
Now, our aim is to show that $2A \approx \rm const$ in Eq.~\eqref{eq:epsilon}, which realizes the prerequisite for $\epsilon_{21}$ to exhibit Nordic walking.
We do so in two steps: First, we consider $A$. For $\epsilon_{21}\approx 0$, we find a fast RG flow of $A$.\footnote{The allowed interval for $A$ is between 0 and 1 and it holds that $c_0<1+A$. Thus, the beta function has a negative coefficient throughout, driving the flow of $A$ towards larger values.} It approaches its fixed point $A_{\ast} = 1$. Thus, without further information on $y_{\tau}$, we obtain
\begin{eqnarray}
    \epsilon_{21}(k_{\rm IR}) \sim   \frac{3 }{16 \pi^2}(2 - c_0)\int_{k_{\rm IR}}^{\Lambda_{\rm UV}}y_{\tau}^2\frac{dk}{k}+ \mathcal{O}\left(\epsilon_0 \log \epsilon_0\right)\;.\label{eq:asymptote}
\end{eqnarray}
The coefficient of the beta function of $\epsilon_{21}$ also depends on $y_{\tau}$. The flow $y_{\tau}$ is slow but crucially, it changes sign in the sub-Planckian regime. This results in a non-monotonic flow, so that, overall, $y_{\tau}$ varies very little throughout this regime. In fact, during the RG flow between the Planck scale and the electroweak symmetry breaking scale, $y_\tau$ shows only $\sim 10\%$ variations.
Thus, we can approximate $y_{\tau}\approx \rm const$, leading to
a beta function for $\epsilon_{21}$, which is approximately constant. This results in Nordic walking.  
As a consequence, the initial condition $\epsilon_0$ does not appreciably affect $\epsilon(k_{\rm IR})$, as long as the assumption that $\epsilon_0$ is small, holds. We illustrate this in Fig.~\ref{fig:Asymptotic}.

This gives us the theoretical upper bound  on $m_{\nu_1}$ by fixing the matching scale $k_{\rm IR}=171 \, \rm GeV$ and the value $\Delta m_{21}^2$ at $k_{\rm IR}$, 
\begin{eqnarray}
    m_{\nu_1}^2 \lesssim \frac{16 \pi^2 \Delta m_{21}^2}{3 y_{\tau}^2 (2 - c_0) \log\left(\frac{\Lambda_{\rm UV}}{k_{\rm IR}}\right)}\;.\label{eq:relationmass_to_mass_difference}
\end{eqnarray}
 This relation is a direct consequence of the Nordic-walking regime,  
 and provides a quantitatively precise estimation of the upper boundary in Fig.~\ref{fig:SM}, where it is indicated by the black continuous line.

 Instead, for the case of the asymptotically safe SM, $y_{\tau}\approx \rm const$ is not a good approximation above the Planck scale. For this case, we use relation \eqref{eq:asymptote}, and numerically integrate over a $k$-dependent $y_{\tau}$.

We stress that the theoretical bound we have derived depends on the initial PMNS configuration through $c_0$. For our numerical results, we draw the matrix elements from Gaussian distributions about their central experimental values, with the width set by the experimental uncertainties. The rationale of this choice is explained in App.~\ref{sec:PMNS-mechanism-details}.

\subsubsection{Matching prescription ambiguity for the lepton sector}
\label{sec:matching}

In practice, one terminates the flow at a finite infrared scale where parameters can be matched to experimentally measured quantities like masses. 
For neutrinos, there is no single matching scale for the neutrino mass differences and the mixing angles, because the required experimental data is compiled from experiments across a vast range of energies, i.e., roughly $1\;\rm MeV - 100\; \rm GeV$.

The neutrino parameters are extracted from oscillation experiments by fitting samples at different energy scales, usually ranging across two orders of magnitude. Experimental data is compatible with models where mixing parameters do not depend on the energy scale \cite{Esteban:2024eli,ParticleDataGroup:2026mpi,Capozzi:2025wyn,Super-Kamiokande:1998kpq,Super-Kamiokande:2023ahc,T2K:2023smv,T2K:2024wfn,T2K:2025wet,ANTARES:2012tem,IceCubeCollaboration:2024ssx,NOvA:2025tmb,MINOS:2020llm,KamLAND:2013rgu,DoublECHooz:2019qbj,DayaBay:2022orm,RENO:2018dro,Borexino:2013zhu,SNO:2011hxd,SNO:2025koj}.
Therefore, we can match the experimental data anywhere close to the aforementioned range of scales. In this work, we match all SM parameters at the top-mass $M_t = 171\;\rm GeV$ to avoid taking into account low-energy threshold effects, while following the RG flow across successive decoupling scales for the heavier SM particles.\footnote{We follow the procedure employed in \cite{Eichhorn:2025sux} here; this value of the top pole mass is within $3\sigma$ of the current experimental measurement and ensures stability of the electroweak vacuum.} This is the most conservative choice of matching scale that we can make. This is because a lower matching scale could in principle result in additional accumulated effects from radiative corrections, which would further strengthen our bounds. Thus, this technically simplest choice is also the most conservative one, ensuring that we do not overestimate the strength of our bounds.

To test the effect of a lower matching scale, we consider the tau mass scale $M_{\tau} \approx 1.77 \;\rm MeV$. In that case, the corresponding bounds would be lower than the quoted bound $1.38 \;\textrm{eV}$, for the SM, and $0.75\;\textrm{eV}$, for the asymptotically safe Standard Model. We can estimate these stronger bounds via Eq.~\eqref{eq:electronnumassbound} to be $m_{\nu_e} \lesssim 1.21\;\textrm{eV} $ and $m_{\nu_e} \lesssim 0.72\;\textrm{eV} $, respectively. We nevertheless chose to present the more conservative option.

\subsection{Avoiding the attractor with vanishing mixing angles}
\label{sec:PMNS-mechanism-details}

In Sec.~\ref{sec:FixedPointAttractor}, we saw that the PMNS matrix admits a special fixed point attractor $U_{\star}^1$, corresponding to vanishing mixing angles. 
This means that radiative corrections drive the PMNS matrix towards this configuration from anywhere in the parameter space, except for initial conditions that correspond exactly to one of the other fixed points. Therefore, almost all choices of values for the PMNS matrix at high scales end up closer to the diagonal, no-mixing configuration. 

The no-mixing configuration is clearly incompatible with experimental data. 
The experimentally determined configuration is \cite{ParticleDataGroup:2026mpi},
\begin{eqnarray}
    |U_{\rm exp}| \approx \begin{pmatrix}
        0.823 & 0.548 & 0.147 \\ 
        0.3365 & 0.610 & 0.722 \\ 
        0.464 & 0.572 & 0.676 
    \end{pmatrix}\;.\label{eq:expPMNS}
\end{eqnarray}

In a similar way, the Nordic-walking-attractor is also incompatible with experiments, because it coincides with PMNS configurations with $A=|U_{e1}|^2 + |U_{\mu1}|^2=1$, while the same quantity in \eqref{eq:expPMNS} takes the value $A\approx 0.791$.

In the main text, we have identified three possibilities to avoid a radiatively preferred no-mixing configuration in the PMNS sector: (a) a low cutoff scale, (b) small radiative corrections, or (c) fine-tuned UV initial conditions. We consider a) disfavored by the Higgs mass and c) as theoretically unappealing, because it does not provide an explanation for special values. We therefore focus on b) and ask under which conditions radiative corrections remain sufficiently small to avoid the radiatively preferred but observationally inconsistent no-mixing configuration.

To realize option b), the RG flow must be very slow for any values of the PMNS matrix, so that there is only a very tiny change towards the diagonal, no-mixing configuration, over the entire range of the RG flow. This is the case, if the factors $\frac{y_{\nu_i}^2+y_{\nu_j}^2}{y_{\nu_i}^2-y_{\nu_j}^2} y_j^2$, which drive the RG flow of the PMNS matrix in Eq.~\eqref{eq:PMNS-beta_short}, are sufficiently small.
Hence, a highly degenerate neutrino mass spectrum, in which neutrino mass differences (which are $\sim y_{\nu_i}^2-y_{\nu_j}^2$) are tiny compared to the absolute neutrino mass scale (which is $\sim y_{\nu_i}^2+y_{\nu_j}^2$) results in a near-diagonal mixing matrix. This has previously been observed in \cite{Babu:1993qv,Chankowski:1993tx,Chankowski:1999xc,Casas:1999tg,Antusch:2001ck,Tanimoto:1995bf,Chankowski:2000fp,Haba:2000tx,Chen:2001gk,Ellis:1999my,Chankowski:2001mx,Balaji:2000au,Antusch:2001vn,Miura:2002nz,Antusch:2002rr,Antusch:2003kp,Antusch:2005gp,Casas:2003kh,Parida:2002gz,Ohlsson:2013xva,Xing:2020ijf,Lindner:2005as,Eichhorn:2025sux}.

Here, we exploit this result for the first time in the SM and in a quantitative manner. To do so, we focus on the experimentally determined configuration in Eq.~\eqref{eq:expPMNS}. It does not agree with the attractors and, given our chosen $ \log\left(\frac{\Lambda_{\rm UV}}{171 \;\rm GeV}\right) \approx 40$ and a sufficiently degenerate neutrino mass spectrum, it cannot be obtained in the IR without UV fine-tuning. As a result, if large masses or small mass splittings are realized at any point during the RG evolution, the lepton sector would be dynamically driven towards a non-mixing scenario, contradicting experimental data. In the absence of new physics and no fine-tuning, demanding slow flow (to be quantified precisely in Subsec.~\ref{sec:quantitativeprescription}), leads to an upper bound on the neutrino mass scale.

\subsubsection{Quantifying the avoidance of attractors}
\label{sec:quantitativeprescription}
To avoid fine-tuning, i.e., alternative {\bf c)} in Sec.~\ref{sec:tension-with-strong-mixing}, we must ensure that alternative {\bf b)}, i.e., sufficiently small radiative corrections are realized. To do so, we must specify (i) the RG interval, (ii) a distance measure, and (iii) some threshold beyond which radiative corrections are considered as significant. 
\\

With regard to the RG interval, we consider the RG evolution between a cutoff scale $\Lambda_\text{UV}$ and the top-mass scale $M_t = 171\;\rm GeV$ at which we match all SM parameters.  
The choice of matching scale is ambiguous. However, the dependence of the upper bounds on the matching scale is in practice rather mild. Matching at $M_t = 171\;\rm GeV$ is the most conservative choice (see App.~\ref{sec:matching}). In the main text, we apply the following procedure, first in the Standard Model, assuming no additional new fields between the Planck scale and 171 GeV, see~Fig.~\ref{fig:SM}, and second in the UV-complete asymptotically safe Standard Model, see~Fig.~\ref{fig:AS}.

Measuring distances between PMNS configurations is straightforward with the standard distance in a real vector space. We take the experimentally measured values of the PMNS matrix elements as our reference point. To avoid parameterization dependence of the distance measure, we work in the full nine-dimensional space spanned by the $|U_{ij}|^2$. We thus use the distance 
\begin{eqnarray}\label{eq:expIRdistance}
     D_{\rm PMNS} &=& \sum_{i,j}\left(\left|U_{ij}^{\rm exp}\right|^2 - \left|U_{ij}^{\rm IR}\right|^2\right)^2
\end{eqnarray}
between the measured central values, denoted with a superscript $\rm exp$, and the IR values that result from a given RG evolution, denoted with a superscript $\rm IR$. 

Finally, we need to define a quantitative threshold for $D_{\rm PMNS}$ \textit{beyond} which we consider a PMNS configuration to be radiatively unstable, such that alternative {\bf c)} (fine-tuning), rather than alternative b) (small radiative corrections) is realized.
Any fine-tuning measure is inherently a subjective choice. The only robust information quantification available to us is given by experimental uncertainties about the measured values.

We approximate the experimental measurements in terms of Gaussian distributions, for true values of the mixing angles around the central values, with standard deviations given by the experimental uncertainties.\footnote{The actual distribution may not be a symmetric Gaussian. For our purposes, the underlying interpretation in terms of frequentist or Bayesian statistics is not relevant.} 
The current experimental data~\cite{ParticleDataGroup:2026mpi},
\begin{eqnarray}
    \sin^2\theta_{12} = 0.307 \pm 0.012 \;\;&,&\;\; \sin^2\theta_{23} = 0.533 \pm 0.018 \;\;,\\ 
    \sin^2\theta_{13} = \left(2.17 \pm 0.07\right)\times 10^{-2} \;\;&,&\;\; \delta_{\rm CP} = \left(1.21 \pm 0.19\right) \pi \;\rm rad \;,
\end{eqnarray}
translates into the following $5\sigma$, $3\sigma$ and $95\%$  intervals for the PMNS distance, which we refer to as confidence intervals throughout the paper
\begin{align}
    D_{\rm thres}&=D_{5\sigma} \approx 0.0355 \;, \\ 
    D_{\rm thres}&=D_{3\sigma} \approx 0.0177 \;, \\  
    D_{\rm thres}&=D_{95\%} \approx 0.0056 \;.
\end{align}
We now want to distinguish alternative {\bf b)} (small radiative corrections) and alternative {\bf c)} (no fine tuning). The cleanest distinction is achieved, if the radiative corrections are so small, that the PMNS parameters never leave the experimental confidence intervals during the RG flow. Whenever the RG flow is fast enough so that the PMNS parameters leave a given experimental confidence interval, then the initial condition in the UV has to be \emph{adjusted} to compensate for this. There is, in our opinion, no meaningful distinction between such \emph{adjustment} and \emph{fine-tuning}, because there is no objective measure of how much fine-tuning is acceptable or not. As a consequence,
we initialize the RG flow from random values UV values for the PMNS matrix elements which are drawn from the same distribution as the experimental ones.

In practice, we thus determine whether the RG flow is fast enough to allow the matrix elements to leave a given confidence interval (e.g., 95 \%), or not. This results in the color-coding in Fig.~\ref{fig:SM} and \ref{fig:AS}. The red points correspond to parameter values for which the measured PMNS configuration can be accommodated only with a certain amount of fine-tuning, because it leaves the 5 $\sigma$ confidence interval. In contrast, the non-red color-coding of points corresponds to parameter values for which the measured PMNS configuration can be accommodated without having to resort to any amount of fine-tuning, because the RG flow is sufficiently slow so that alternative {\bf b)} is realized.

In Fig.~\ref{fig:SM} and \ref{fig:AS}, there are green points in the yellow region. This may at first glance appear confusing and indicate that these points correspond to a significant amount of RG flow. This is not the case. These points lie at a larger distance from the central values of the experimental distribution in the IR, compared to their neighbours. This is because they are drawn from the tail of the Gaussian distribution in the UV. In other words, they already start out at a larger distance to the central values, and then change very little under the RG flow, so that they remain at this distance in the IR.
This effect is entirely independent of any physical parameters, in particular, it does not depend on $\Delta m_{12}^2$ or $m_{\nu_e}^2$. It is merely a statistical background with the same properties as the experimental error distribution. This statistical background becomes visible in regions where the radiative corrections that we seek to quantify are negligible, cf.~lower-right corner in Fig.~\ref{fig:SM} and \ref{fig:AS}.
\\

\bmhead{Acknowledgements}
We acknowledge the European Research Council's (ERC) support under the European Union’s Horizon 2020 research and innovation program Grant agreement No.~101170215 (ProbeQG).

\bibliography{sn-bibliography}

\end{document}